\documentclass[aip,jap,preprint,superscriptaddress,amsmath,amssymb,
               longbibliography,showkeys]{revtex4-2}
\usepackage{graphicx,booktabs}
\usepackage{microtype}
\usepackage[hidelinks]{hyperref}

\graphicspath{{figures/}}
\newcommand{\fprop}{f_{\mathrm{prop}}}
\newcommand{\Factive}{\mathbf{F}^{\mathrm{a}}}
\newcommand{\EP}{\mathrm{SE}_{\max}}
\hypersetup{
  pdftitle={Competition between propulsion and membrane adhesion in deformable active rings},
  pdfauthor={Walas Silva-Oliveira, Vanessa Coelho-Santos, Marcos Gouveia, Rui D. Travasso, and José Rafael Bordin}
}

\begin{document}

\title{Competition between propulsion and membrane adhesion in deformable active rings}

\author{Walas Silva-Oliveira}
\affiliation{Programa de Pós-Graduação em Modelagem Matemática, Instituto de Física e Matemática, Universidade Federal de Pelotas, Pelotas, Brazil}

\author{Vanessa Coelho-Santos}
\affiliation{Faculty of Medicine (FMUC), University of Coimbra, Coimbra, Portugal}
\affiliation{Coimbra Institute for Biomedical Imaging and Translational Research (CIBIT)-Institute for Nuclear Sciences Applied to Health (ICNAS),  University of Coimbra , Coimbra, Portugal}
\affiliation{Multidisciplinary Institute of Ageing (MIA-Portugal), University of Coimbra, Coimbra, Portugal}

\author{Marcos Gouveia}
\affiliation{Group of Numerical Methods in Engineering, School of Civil Engineering, and CITEEC, Campus de Elviña s/n, 15008, Universidad a Coruña, A Coruña, Spain}

\author{Rui D.M. Travasso}
\affiliation{CFisUC, Departamento de Física, Universidade de Coimbra, Coimbra, Portugal}

\author{José Rafael Bordin}
\email{jrbordin@ufpel.edu.br}
\affiliation{Departamento de Física, Instituto de Física e Matemática, Universidade Federal de Pelotas, Pelotas, Brazil}
\affiliation{Fachbereich Physik, Universit\"at Konstanz, Konstanz, Germany}

\begin{abstract}
The motion of cells in crowded tissue depends on the force generated
within each cell and on the mechanical interactions between neighbors.
We study this coupling in two-dimensional Langevin simulations
of deformable rings containing self-propelled trimers. We compare
their motion at matched contour area fractions to account for
changes in the area enclosed by the rings. Adding membrane
attraction while keeping a fixed short-range repulsion slows weakly driven
rings, and the speed difference between adhesive and repulsive
rings decreases at stronger propulsion. Crowding also narrows the
rings and increases internal rod order. At fixed propulsion, the
resultant active force increases in magnitude even as the
displacement along the initial polarization falls. Our results
show how internal propulsion modulates the mechanical effect of
adhesion and how crowding changes the displacement produced by
the active force.
\end{abstract}

\maketitle

\section{Introduction}

Collective cell migration results from the coupling of force generation within individual
cells with the mechanical interactions between them. This coupling
allows cells to advance together during morphogenesis and wound
repair and shapes how groups of cell invade surrounding
tissue~\cite{Friedl2009,Ladoux2017,Cheung2025}. Adhesive junctions
transmit forces between neighboring cells, while rearrangements require the
same junctions to deform, remodel, or separate. For example, in keratinocyte
colonies, cadherin-based adhesion redistributes traction forces
toward the colony boundary~\cite{Mertz2013} while, in epithelial clusters of defined geometry, the orientation of
cell--cell contacts relative to the direction of motion influences
migration efficiency~\cite{Vercruysse2024} and,  in the neural crest,
cell collisions can redirect polarity and coordinate
migration~\cite{CarmonaFontaine2008}. Relating these local
interactions to the motion of a cell or a tissue remains a central
problem in multiscale mechanobiology~\cite{Alert2020,Kasuba2026}. 

The mechanical and regulatory roles of an adhesive contact can act
together. Using photoswitchable linkers between adjacent membranes,
\citet{Bijonowski2025} showed that intercellular binding can increase
membrane tension and trigger signaling that promotes collective
migration. \citet{Fu2024} found that E-cadherin-dependent signaling
regulates junctional viscosity and changes the pattern of motion
within a spreading epithelium at comparable front speeds. In mixed breast cancer monolayers, highly motile cells can recruit
their neighbors into coordinated motion once they form a connected
network across the monolayer. E-cadherin-dependent signaling helps
to align the protrusions of neighboring cells with the direction of
collective migration~\cite{Barzaghi2026}. These
studies motivate exploring the interplay between the strength of adhesive coupling, the
forces generated by each cell, and the resulting cell motion. 
For a given internal drive, an adhesive contact can transmit that
drive to a neighbor and increase the work needed to separate the
two cells~\cite{Edgar2022}. How strongly either effect is reflected in
cell displacement will depend on the magnitude and persistence of
the active force.

Cell--matrix adhesion adds another mechanical ingredient. Integrin
attachments transmit traction to the substrate, and their response
to load depends on the local mechanical
environment~\cite{Palecek1997,Chastney2025,Montes2023,van2014mechanical,ramos2018capillary,santos2015force}. Both the
geometry of confinement and the relaxation of the matrix influence cell migration~\cite{Pathak2012,Charbonier2025}. In simulations
of single cells moving through dense fibrous networks,
\citet{MoreiraSoares2020} found that adhesion to the fibers changes
cell shape and can enhance migration. In gastric epithelial
models, extrusion assays and simulations showed that the effect
of E-cadherin dysfunction on basal extrusion depends on cell
attachment to the matrix and on the gland architecture~\cite{Melo2023}.
Together, these results illustrate how the identity of the
adhesive partner and the geometry around a cell can influence
the outcome of an adhesive interaction.

Crowding introduces a related complication. 
Changing the number of cells per unit area can also change
the area occupied by each cell, the geometry of its contacts,
and the organization of its force-generating machinery.
Experiments on epithelia link cell shape and anisotropy to
collective rearrangements and tissue
flow~\cite{Garcia2015,Park2015,Wang2020}. Active vertex and
phase-field models show how motility and deformability can
change the collective state, from dynamical arrest to
segregation or phase separation~\cite{Bi2016,Huang2023,Hopkins2023,Saito2024}.
Models with cohesive contacts further show that adhesion and
contact-induced reorientation can jointly organize a group of cells~\cite{Smeets2016}. Explicit junctional viscosity and
fluctuating adhesion offer additional mechanisms by which
contacts can alter tissue fluidity~\cite{Nguyen2026,Graham2026}.

Even for active colloids with short-range attraction, propulsion
can change whether the particles remain dispersed or
phase-separate~\cite{Redner2013}. In a deformable assembly,
adhesion can also alter the amount of space that each cell occupies.
For example, when adhesion increases the  area enclosed by
each cell, the resulting increase in coverage can reduce the
space available for cell rearrangement. A speed difference at fixed
nominal packing can then be a consequence of both changing cell--cell attraction
and/or cell coverage. Comparing states with the same
contour area fraction makes it possible to ask how attraction
changes the displacement once this difference in occupied area
has been accounted for. The contact geometry and the organization
of the active components can still respond to the attraction.

The simulation of rings and vesicles driven from within provides a way to follow
the emergence of cell-scale propulsion. Polymer ring models can
assign a propulsion direction that follows the recent motion
of the cell~\cite{Teixeira2021,Wen2022}. With self-propelled rods
inside a ring, steric alignment can generate a net force whose
magnitude and direction follow directly from the rod
configuration~\cite{Peruani2006,Bar2020}. In the single-ring model
of \citet{Abaurrea2017}, the steric interactions of the rods with
each other and the boundary are sufficient to produce cell-like
motion. In a related two-dimensional model of deformable vesicles,
the organization of membrane-bound active filaments couples
vesicle shape to motility~\cite{AbaurreaVelasco2019}.

Experiments on active colloids in lipid vesicles show
that the encapsulated particles can deform the boundary, and
simulations show how the boundary geometry in turn organizes
the active contents~\cite{Vutukuri2020,Peterson2021,Lee2023,VanderHam2026}.
For assemblies of deformable vesicles with repulsive
interactions, \citet{Schonhofer2025} showed that collisions can
reorganize the rods into apolar groups and reduce translational movement.
An attractive interaction introduces another possibility for
the cells to slow down. Cells can generate a substantial active force and still
advance little if that force acts against adhesive contacts or
changes direction before producing an appreciable displacement.
Measuring both rod order and translation allows us to test
whether the slowing coincides with a decrease or an increase in
the resultant force.

A cell can change its in-plane footprint at nearly constant volume
by adjusting its height. Planar vertex and Voronoi models commonly
represent the resistance to such deformations through an energy
penalty around a preferred cell area~\cite{Bi2016}. Here, we use an
explicit elastic contour to follow how forces generated inside a
cell are transmitted to its neighbors. The enclosed trimers push
on the membrane through steric contacts, and their orientations
determine the magnitude and direction of the resultant propulsion.
The trimers also resist compression of the cavity. Its area
adjusts to their loading, to the elasticity of the membrane, and
to the forces exerted by neighboring rings.

We vary the propulsive force per trimer and the membrane interaction
independently. To assess the effect of attraction, we compare rings
with the same short-range repulsive force and interpolate their
speeds at matched contour area fraction. This comparison accounts
for differences in mean coverage associated with deformation.
We also follow initially contacting pairs to examine how adhesion
affects their separation as the rings move through the assembly.

\section{Model and methods}

\subsection{Deformable cells and internal propulsion}

\begin{figure}[!htbp]
  \centering
  \includegraphics[width=\linewidth]{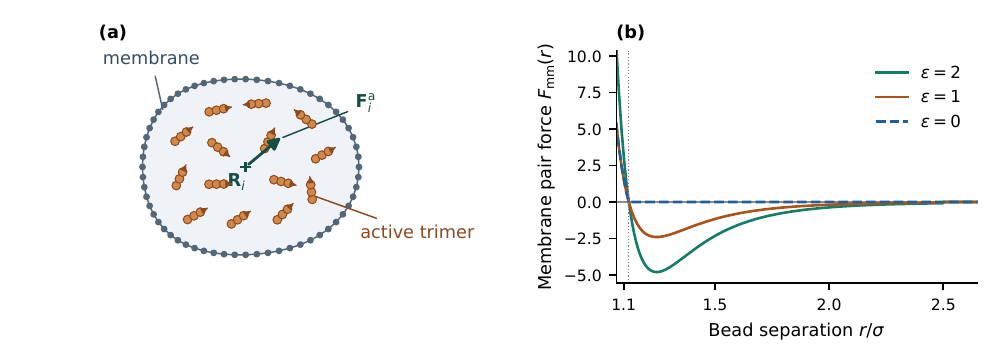}
  \caption{Model cell and membrane pair force. (a) A passive ring
  encloses self-propelled trimers. The small arrows show the propulsion
  direction of individual rods. The green arrow indicates the resultant
  active force \(\Factive_i\), drawn from the membrane center
  \(\mathbf{R}_i\) for illustration. (b) Radial force between membrane
  beads for the three values of \(\epsilon\). Positive force denotes
  repulsion. The vertical dotted line marks the Lennard-Jones minimum,
  \(r_m=2^{1/6}\sigma\). The repulsive forces for \(\epsilon=0\) and \(1\)
  coincide to the left of \(r_m\).}
  \label{fig:model}
\end{figure}

Each cell is modeled as a closed bead-spring membrane enclosing \(N_r=14\) active
trimers [Fig.~\ref{fig:model}(a)]. Consecutive membrane beads are connected
by finitely extensible nonlinear elastic (FENE) bonds. A harmonic bending
penalty acts on triplets of consecutive membrane beads and favors a
straight local configuration. Two stiff harmonic bonds and a harmonic
angle with rest value \(\pi\) give each trimer its elongated shape. The
beads move in the \(xy\) plane with periodic boundaries in both
directions.

Given a bond length \(r\) and angle \(\vartheta\) at the middle bead, the
bond energies are
\begin{align}
 U_{\mathrm{FENE}}(r)
 &= -\frac{k_{\mathrm F}\Delta r_{\max}^2}{2}
      \ln\!\left[1-\frac{(r-r_0)^2}{\Delta r_{\max}^2}\right],
      & |r-r_0|&<\Delta r_{\max}, \\
 U_{\mathrm{rod}}(r)
 &= \tfrac12 k_{\mathrm r}(r-r_{\mathrm r})^2,\qquad
 U_{\mathrm{bend}}(\vartheta)
 = \tfrac12 k_\vartheta(\vartheta-\pi)^2. &&
\end{align}
All the parameter values are shown in Table~\ref{tab:model}. The parameters \(r_0\) and \(r_r\) are the rest lengths of the
membrane and trimer bonds, respectively. The stiffness \(k_F\)
sets the response of the membrane bond to small extensions, and
\(\Delta r_{\max}\) bounds its deviation from \(r_0\). The trimer
bond stiffness \(k_r\) and the larger angular stiffness of the
trimers keep them nearly straight. The initial ring radius \(R_0\)
defines the reference area \(\pi R_0^2\) used in the nominal packing
fraction.

Let \(\sigma\) be the membrane Lennard--Jones length and \(E_0=1\)
the reference energy scale. For a bead pair of types \(a\) and
\(b\), separated by \(r\), the Weeks--Chandler--Andersen potential
is\cite{Weeks1971}
\[
U_{\mathrm{WCA}}^{ab}(r)=
\begin{cases}
4E_0\left[
(\sigma_{ab}/r)^{12}-(\sigma_{ab}/r)^6+\tfrac14
\right], & r<2^{1/6}\sigma_{ab},\\
0, & r\ge 2^{1/6}\sigma_{ab}.
\end{cases}
\]
The cutoff retains the repulsive branch of the Lennard--Jones
interaction. The energy shift makes the potential continuous at
the cutoff. We use \(\sigma_{ab}=\sigma\) for rod--rod interactions
and \(\sigma_{ab}=1.25\sigma\) for rod--membrane interactions.

For membrane bead pairs, \(\epsilon=0\) denotes the WCA reference
with \(\sigma_{ab}=\sigma\). For \(\epsilon=1\) and \(2\), we use
\(4\epsilon E_0[(\sigma/r)^{12}-(\sigma/r)^6]\), truncated at
\(2.5\sigma\) with zero energy shift. This prescription applies
to membrane bead pairs within and between rings. At \(\epsilon=1\),
the force below \(2^{1/6}\sigma\) coincides with the WCA force,
and the force is attractive from that distance to the cutoff.
Increasing \(\epsilon\) to \(2\) strengthens both branches.

For rod \(j\) in cell \(i\), the polar unit vector \(\mathbf{u}_{ij}\)
points from the first to the last bead along the trimer. The total axial
force \(\fprop\mathbf{u}_{ij}\) is distributed equally over its three
beads. The resultant active force is therefore
\begin{equation}
 \Factive_i(t)=\fprop\sum_{j=1}^{N_r}\mathbf{u}_{ij}(t)
              =\fprop N_r\,\mathbf{p}_i(t),
 \qquad
 \mathbf{p}_i(t)=\frac{1}{N_r}\sum_{j=1}^{N_r}\mathbf{u}_{ij}(t).
 \label{eq:active}
\end{equation}
The rod forces drive the passive membrane through bead interactions.

Rod--rod and rod--membrane excluded-volume interactions use the
Weeks--Chandler--Andersen (WCA) potential~\cite{Weeks1971}. For membrane interaction index \(\epsilon=0\) the membrane beads also interact through WCA with unit
energy scale. For \(\epsilon>0\), the membrane interaction is the
Lennard-Jones potential \(4\epsilon[(\sigma/r)^{12}-(\sigma/r)^6]\)
truncated at \(2.5\sigma\), with zero energy shift
[Fig.~\ref{fig:model}(b)]. The pair interaction applies to membrane beads
in the same cell and in different cells. The change from \(\epsilon=0\)
to \(1\) introduces the attractive tail with the same force on the
repulsive branch. The change to \(\epsilon=2\) increases the strength
of both branches.

\subsection{Simulation protocol and area fractions}

The dynamics is integrated by velocity Verlet with a Langevin thermostat
in ESPResSo 4.2.2~\cite{Weik2019}. Initially circular rings are placed on
a staggered lattice. After a passive warm-up, the
in-plane box dimensions are rescaled together in steps, with relaxation
between changes, to reach the desired density. The preparation is
followed by equilibration with ramped rod propulsion and production in
a fixed box. In the reference input the propulsion ramp restarts at
the beginning of production. Table~\ref{tab:model} gives the campaign
settings and the reference input parameters for the microscopic model.

\begin{table}[!htbp]
\centering
\caption{Simulation grid and reference input parameters. Lengths are given
in units of the membrane Lennard-Jones diameter \(\sigma=1\). The energies, forces
and times are in simulation units.}
\label{tab:model}
\small
\begin{tabular}{@{}p{.57\linewidth}p{.37\linewidth}@{}}
\toprule
Quantity & Value \\
\midrule
Number of cells and rods per cell & \(N_c=128,\quad N_r=14\) \\
Reference ring radius and beads per ring & \(R_0=10,\quad N_m=62\) \\
Membrane bond \(r_0,\ k_{\mathrm F},\ \Delta r_{\max}\) & \(1,\quad 500,\quad 1.8\) \\
Membrane angle stiffness and rest angle & \(10,\quad \pi\) \\
Rod bond \(r_{\mathrm r},\ k_{\mathrm r}\) & \(1,\quad 3000\) \\
Rod angle stiffness and rest angle & \(300,\quad \pi\) \\
WCA energy scale and diameters\newline(rod--rod, rod--membrane)
   & \(1,\quad 1,\quad 1.25\) \\
Temperature and in-plane Langevin friction & \(k_{\mathrm{B}}T=1,\quad \gamma=1\) \\
Rod force update interval and force dipole & \(1\text{ step},\quad f_{\mathrm{dip}}=0\) \\
Integration step and snapshot spacing & \(\delta t=10^{-3},\quad \Delta t=100\) \\
Propulsion force and membrane interaction index & \(\fprop=5,10,15,\quad \epsilon=0,1,2\) \\
Target nominal packing fraction & \(\phi=0.50,0.55,\ldots,1.25\) \\
\bottomrule
\end{tabular}
\end{table}

The nominal packing fraction uses the reference area of an initially
circular cell, \(\phi=N_c\pi R_0^2/(L_xL_y)\), with \(L_x,L_y\) denoting the box side lengths. We label conditions by their target \(\phi\). The
box areas used in production were close to these targets. Since a
deformable contour can enclose a different area, we also use the
measured contour area fraction
\begin{equation}
 \phi_A=\left\langle \frac{\sum_{i=1}^{N_c}A_i(t)}{L_xL_y}\right\rangle_t ,
 \label{eq:area}
\end{equation}
where \(A_i\) is the area enclosed by the polygon formed by the membrane
bead centers. The expression adds each cell's area individually and
counts any overlap in each contributing contour. 

\subsection{Membrane geometry and rod order}

We reconstruct each ring across the periodic boundaries using
minimum-image increments along the contour. With \(\mathbf{r}_{im}\)
the resulting positions of its \(N_m\) membrane beads,
\(\mathbf{R}_i=N_m^{-1}\sum_m \mathbf{r}_{im}\) is the membrane
center of mass. The instantaneous tensor of gyration is
\begin{equation}
 \mathbf{G}_i=\frac{1}{N_m}\sum_{m=1}^{N_m}
      (\mathbf{r}_{im}-\mathbf{R}_i)(\mathbf{r}_{im}-\mathbf{R}_i)^\mathsf{T}.
 \label{eq:gyration}
\end{equation}
Its eigenvalues \(\lambda_{\min}\) and \(\lambda_{\max}\) are the
mean-square extents along the two principal axes. We consider the gyration radius
\(R_g^2=\lambda_{\min}+\lambda_{\max}\) and the asphericity
\(b=(\lambda_{\max}-\lambda_{\min})^2/(\lambda_{\max}+\lambda_{\min})^2\).
The eigenvector of \(\lambda_{\max}\) determines the apolar major-axis
orientation \(\psi_i\). We use the area per contour to evaluate the
mean internal rod density \(\langle N_r/A_i\rangle\).

At each time we compute the polar magnitude \(P_i=|\mathbf{p}_i|\)
and the scalar nematic order
\begin{equation}
 S_i=\left|\frac{1}{N_r}\sum_{j=1}^{N_r}e^{2\mathrm{i}\theta_{ij}}\right|,
 \qquad \mathbf{u}_{ij}=(\cos\theta_{ij},\sin\theta_{ij}).
 \label{eq:nematic}
\end{equation}
The symbols \(P\) and \(S\) without a cell index denote averages of the
cell-level magnitudes over cells and time. These are internal order
parameters. For a finite set of isotropically oriented rods, the magnitudes
already have a positive mean, approximately
\(\sqrt{\pi/(4N_r)}\) for independent orientations. To relate internal
order to cell shape, we also measure
\(Q_{\mathrm{axis}}=\langle N_r^{-1}\sum_j
\cos[2(\theta_{ij}-\psi_i)]\rangle\), which is positive for alignment
with the major axis.

\subsection{Interval speed, directional displacement and uncertainty}

The displacement of a cell is
\(\Delta_\tau\mathbf{R}_i=\mathbf{R}_i(t+\tau)-\mathbf{R}_i(t)\),
where the membrane centers are unwrapped in time. We measure the
mean interval speed \(\bar v(\tau)=\langle|\Delta_\tau\mathbf{R}_i|\rangle/\tau\)
with \(\tau=\Delta t\) for all comparisons of speed. We divide
\(\bar v(\Delta t)\) by the mean resultant active force magnitude
\(\langle|\Factive_i(t)|\rangle\) from Eq.~\eqref{eq:active}, evaluated
at the start of each displacement interval. The ratio measures the
displacement rate per unit active force on the sampling timescale.

To quantify the motion along the initial polar direction, we use
\begin{equation}
 L_\parallel(\tau)=\big\langle
 \Delta_\tau\mathbf{R}_i\cdot\widehat{\mathbf p}_i(t)\big\rangle,
 \qquad \widehat{\mathbf p}_i=\mathbf p_i/|\mathbf p_i|.
 \label{eq:projected}
\end{equation}
The averages are first taken over cells for each time origin and then
over the available time origins. We check how much of the initial
polarization remains at the next frame by evaluating the autocorrelation
of the polarization vector and of its direction
(Appendix~\ref{app:polarization}).

To estimate temporal variability, we divide each trajectory into
4, 6, 8, 12 and 16 contiguous blocks in turn, keeping all cells in a
frame together~\cite{Flyvbjerg1989}. Interval observables use pairs
with both times within a block. For each partition we compute the
standard error of the block averages. The plotted error bars show
\(\EP\), the largest of the five estimates. We assess contrasts by
allowing each input mean to vary within \(\pm2\EP\). The resulting ranges
describe sensitivity to within-trajectory fluctuations. 

For the effect of the membrane interaction, we report the relative
change in speed \(100(\bar v_\epsilon/\bar v_0-1)\) at fixed propulsion.
We evaluate it at equal nominal \(\phi\) and at equal measured \(\phi_A\)
using piecewise linear interpolation. The comparison uses the overlapping
range of the curves. In the matched-area contrasts, the sensitivity
ranges include uncertainty in both \(\bar v\) and the measured
abscissa \(\phi_A\).

\section{Results and discussion}

\begin{figure}[!htbp]
  \centering
  \includegraphics[width=\linewidth]{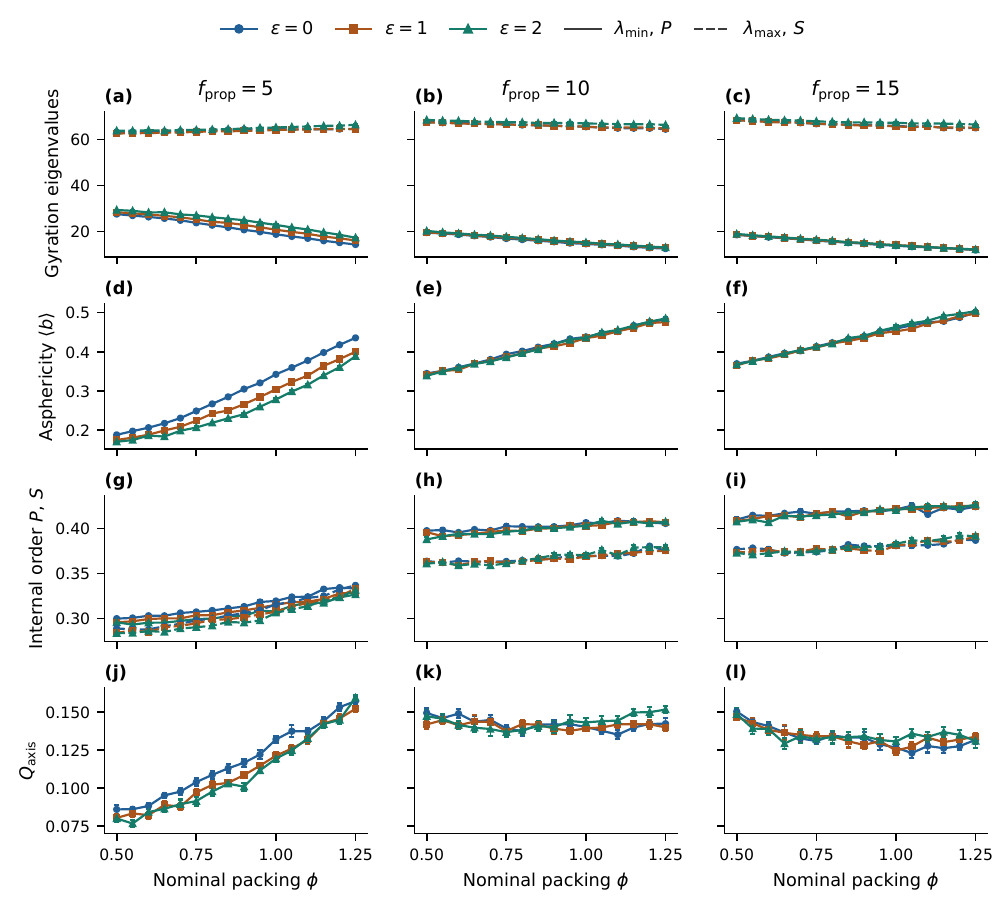}
  \caption{Membrane geometry and internal rod order as a function of
  nominal packing. Columns correspond to the three propulsion forces.
  Panels (a)--(c) show the mean principal eigenvalues of the membrane
  gyration tensor, (d)--(f) show the mean asphericity, and (g)--(i) show
  polar order \(P\) and nematic order \(S\). Panels (j)--(l) show \(Q_{\mathrm{axis}}\), the projection of the
trimer nematic order onto the membrane major axis. Error bars give
  \(\EP\) for each observable. Connecting lines guide the eye.}
  \label{fig:structure}
\end{figure}

As expected, membrane attraction slows the rings most strongly at weak propulsion.
The shape of the rings matters for this response because it determines
both the space occupied in the assembly and the confinement of the
trimers inside each ring. As nominal packing increases, the rings
enclose less area and contract mainly along their short axis across all propulsion and attractions, as shown in Figs.~\ref{fig:structure}(a)--(f). This preferential narrowing
accounts for the increase in asphericity. At weak propulsion,
attractive rings remain rounder and enclose more area at the same
nominal packing. At stronger propulsion, the rings already deform
appreciably at the low-packing end of the series, where the trimers
can press against the membrane from within (Figs.~\ref{fig:structure}(d)--(f)). The shape of a crowded
ring thus reflects the loads applied to both sides of its membrane.

Each ring contains the same number of trimers, so narrowing the cavity
increases their density. The rise in \(S\) with packing at all three
propulsion forces [Fig.~\ref{fig:structure}(g)--(i)] is consistent
with steric confinement favoring parallel and antiparallel
configurations of elongated particles~\cite{Bar2020,VanderHam2026}.
To characterize the orientation of this order relative to the
membrane, we measure
\(Q_{\mathrm{axis}}=\langle S_i\cos[2(\alpha_i-\psi_i)]\rangle\),
where \(\alpha_i\) is the angle of the rod nematic director and
\(\psi_i\) is that of the membrane major axis. The positive values
of \(Q_{\mathrm{axis}}\) indicate a net preference of the nematic
order for the long axis across the sampled conditions.

Crowding makes the rings more aspherical at all three propulsion
forces, as we show in Fig.~\ref{fig:structure}(d)--(f). On the other hand, the response of
\(Q_{\mathrm{axis}}\) to packing depends on the propulsion
[see Fig.~\ref{fig:structure}(j)--(l)]. At weak propulsion,
\(Q_{\mathrm{axis}}\) grows by a larger fraction than \(S\), consistent
with the narrowing cavity increasingly favoring rod orientations
along its long axis. At intermediate propulsion,
\(Q_{\mathrm{axis}}\) changes little over the packing range. At the
strongest propulsion, it decreases overall as \(S\) rises. In this
case a smaller fraction of the nematic order projects onto the
major axis as the ring becomes more elongated.

At low packing, the two stronger drives give a larger
\(Q_{\mathrm{axis}}\) than the weakest drive, consistent with aligned
trimers deforming the membrane from within. At high packing,
\(Q_{\mathrm{axis}}\) is higher for the weakly driven rings,
whose contours are less aspherical. Contacts with neighbors
constrain the membrane from outside while the driven trimers
exert forces from within. These two loads can favor different
directions of membrane deformation and internal alignment.

\begin{figure}[!htbp]
  \centering
  \includegraphics[width=\linewidth]{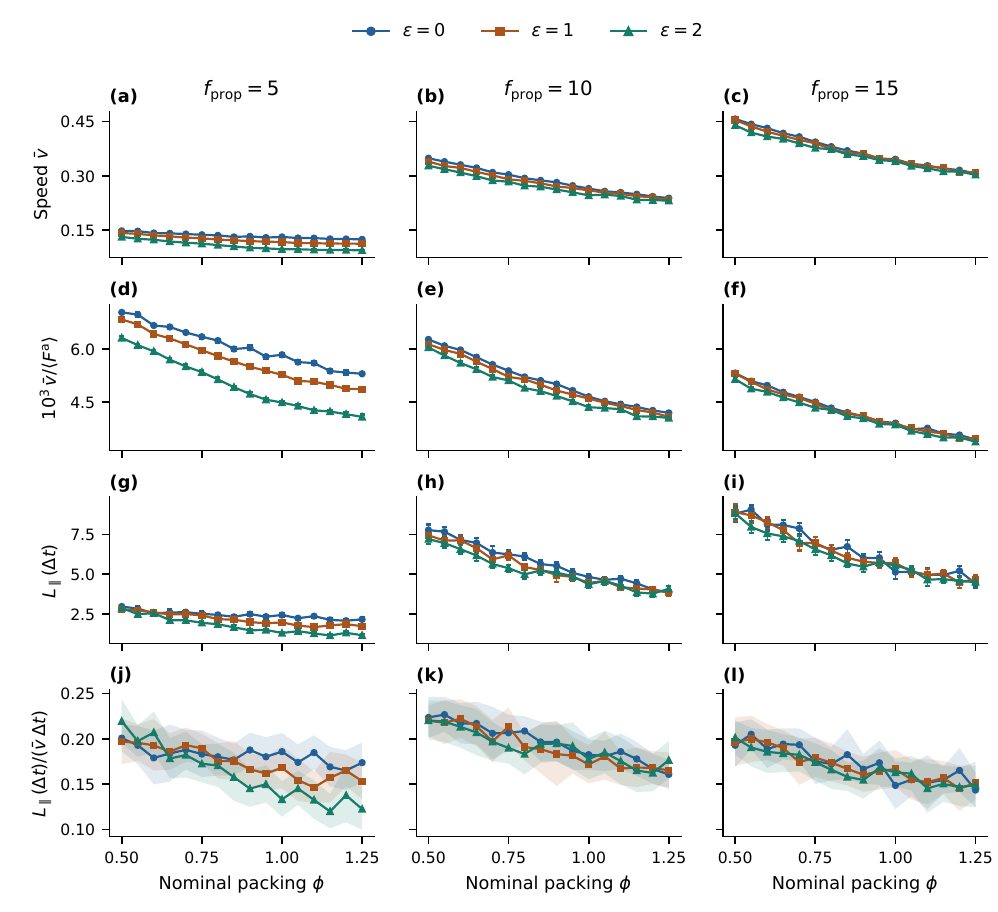}
  \caption{Ring transport over the sampling interval \(\Delta t\)
  as a function of the nominal packing fraction \(\phi\). Each column
  corresponds to a different propulsion force. Panels (a)--(c) show
  the mean interval speed \(\bar v\), (d)--(f) the speed divided by the
  mean magnitude of the resultant active force, and (g)--(i) the
  mean displacement along the initial polarization,
  \(L_\parallel(\Delta t)\). Panels (j)--(l) show the projected
  displacement divided by the mean displacement magnitude,
  \(L_\parallel(\Delta t)/[\bar v(\Delta t)\Delta t]\).
  Error bars in panels (a)--(i) give \(\EP\). Shaded bands in
  panels (j)--(l) show the sensitivity range obtained by varying
  the numerator and denominator independently within their
  respective \(\pm2\EP\) ranges.}
  \label{fig:transport}
\end{figure}

The mean interval speed of the rings decreases with packing, as shown in Fig.~\ref{fig:transport}(a)--(c). In the vesicles studied by
\citet{Schonhofer2025}, collisions flatten the membrane into an
oblate disk. The loss of enclosed volume disrupts the polar rod
cluster, and the rods spread around the rim with predominantly
outward orientations. Forces on opposite sides of the vesicle then
cancel, reinforcing the slowdown caused by collisions. In our
planar rings, compression creates a narrow cavity that favors a
common alignment axis. Either direction along that axis is available
to a trimer, and the increase in \(P\), see Fig.~\ref{fig:structure}(g)--(i), indicates a growing imbalance
between orientations. At fixed \(\fprop\), this gives a larger
mean active resultant [Eq.~\eqref{eq:active}] even as the rings
slow down. Interestingly, the speed also falls for purely repulsive rings, where
steric contacts alone restrict the advance of the membranes.

Normalizing the speed by the mean magnitude of the active resultant
accentuates its decline with packing, as shown in Fig.~\ref{fig:transport}(d)--(f). This ratio relates the net
translation over a sampling interval to the thrust at its start.
As packing increases, the trimers exert a larger resultant, yet
the membrane advances a shorter distance per unit of that drive.

To analyze the distance that a ring travels, the displacement along the initial polarization,
\(L_\parallel(\Delta t)\), was evaluated. It stays positive and decreases with packing, as indicated in Fig.~\ref{fig:transport}(g)--(i). Normalizing by the mean displacement
magnitude gives a measure of directional alignment in which longer
displacements carry more weight. Its decline in Fig.~\ref{fig:transport}(j)--(l) shows that crowding both shortens
the net displacements and weakens their bias toward the initial
polarization. At the two higher drives, this decline is also apparent
for purely repulsive rings. A ring pushing into another membrane
can move along the contact and gain displacement transverse to its
initial drive. The drive itself can turn between saved configurations
(Appendix~\ref{app:polarization}). Since \(L_\parallel\) integrates the
velocity component along the initial direction, early forward
motion contributes to it even after the ring has turned.

At weak propulsion, attractive rings enclose more area than
repulsive rings at the same nominal packing. Their contours
therefore occupy a larger fraction of the plane, which can
contribute to the difference in speed. To account for this
difference, we compare states with the same time-averaged sum
of contour areas per unit box area, \(\phi_A\). The speed gap
narrows at high packing [Fig.~4(a) and (d)], and a slowdown
persists for \(\epsilon=1\). This comparison adds an attractive
tail at fixed short-range repulsion. At matched coverage, ring
shape, number density, and the arrangement of contacts can
still differ between states. The speed contrast thus includes
the changes in local geometry that accompany attraction.

\begin{figure}[!htbp]
  \centering
  \includegraphics[width=\linewidth]{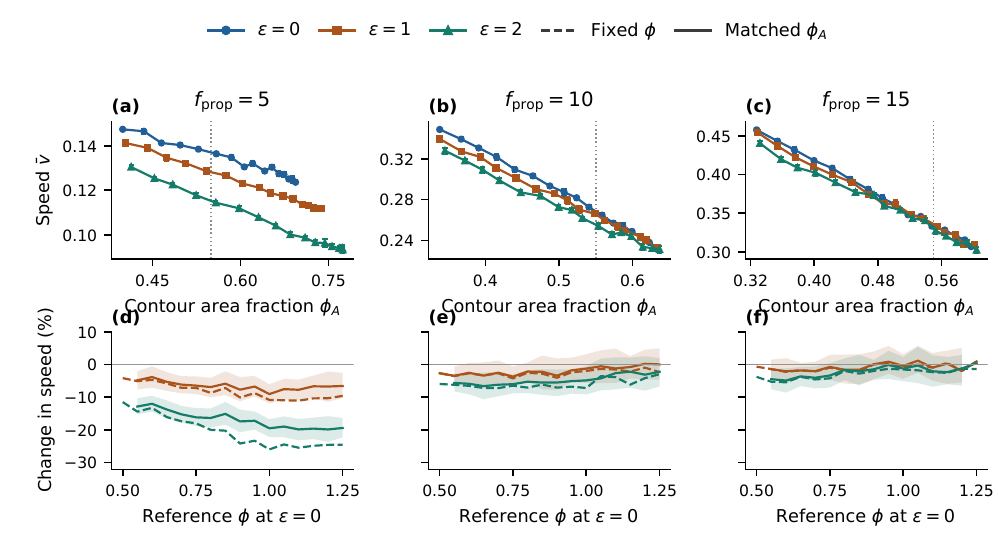}
  \caption{Speed contrasts at fixed nominal packing and at matched
  contour area fraction. Panels (a)--(c) plot the interval speed
  against \(\phi_A\), with temporal error bars on the speed. The
  vertical line marks \(\phi_A=0.55\). Panels (d)--(f) show the
  change in speed relative to \(\epsilon=0\), at the nominal
  \(\phi\) or at the measured \(\phi_A\) of the reference point
  shown on the horizontal axis. Shading gives the temporal
  sensitivity range for the matched-area contrast.}
  \label{fig:matched}
\end{figure}

At matched coverage and weak propulsion, adding attraction produces
a larger fractional decrease in the mean speed than in the mean
magnitude of the resultant active force. The rings therefore travel
less per unit of initial thrust over the sampling interval. The
slowdown weakens as propulsion increases. At intermediate drive,
the largest speed reduction occurs for \(\epsilon=2\), which
strengthens both the repulsive and attractive branches of the
membrane interaction. At the strongest drive, the three interactions
give comparable speeds at \(\phi_A=0.55\). The deeper potential
has a larger effect on speed at lower coverage [Fig.~\ref{fig:matched}(f)].

Here, we chose \(\phi_A=0.55\) to illustrate a relatively crowded state
within the contour area range shared by all nine combinations of
propulsion force and membrane interaction.  We evaluated the contrasts at seven coverages between \(0.45\)
and \(0.59\) to check how the choice of reference affects the
interpretation. At every tested coverage, adding the attractive
tail at fixed short-range repulsion slowed the rings most strongly
at weak propulsion. Attraction increased contact retention at all
three propulsion forces. With the deeper Lennard--Jones potential,
initially contacting pairs also separated less at the strongest
drive. The comparison at \(\phi_A=0.55\) therefore illustrates
trends that are consistent across the tested coverages.

\begin{table}[!htbp]
  \centering
  \caption{Relative change in interval speed, in percent, at
  \(\phi_A=0.55\). The reference is the \(\epsilon=0\) curve at
  the same \(\fprop\). The brackets give the temporal sensitivity
  range with \(\pm2\EP\) variations in the input means.}
  \label{tab:contrasts}
  \begin{tabular}{|@{}r|c|c@{}|}
    \toprule
    \(\fprop\) & \(\epsilon=1\) & \(\epsilon=2\) \\
    \midrule
    5  & \(-6.5\;[-9.1,-3.6]\) & \(-15.9\;[-18.5,-13.2]\) \\
    10 & \(-1.1\;[-5.3,+3.0]\) & \(-4.9\;[-8.9,-0.9]\) \\
    15 & \(+1.0\;[-2.6,+5.0]\) & \(-0.8\;[-5.8,+4.4]\) \\
    \bottomrule
  \end{tabular}
\end{table}

\begin{figure}[!htbp]
  \centering
  \includegraphics[width=\linewidth]{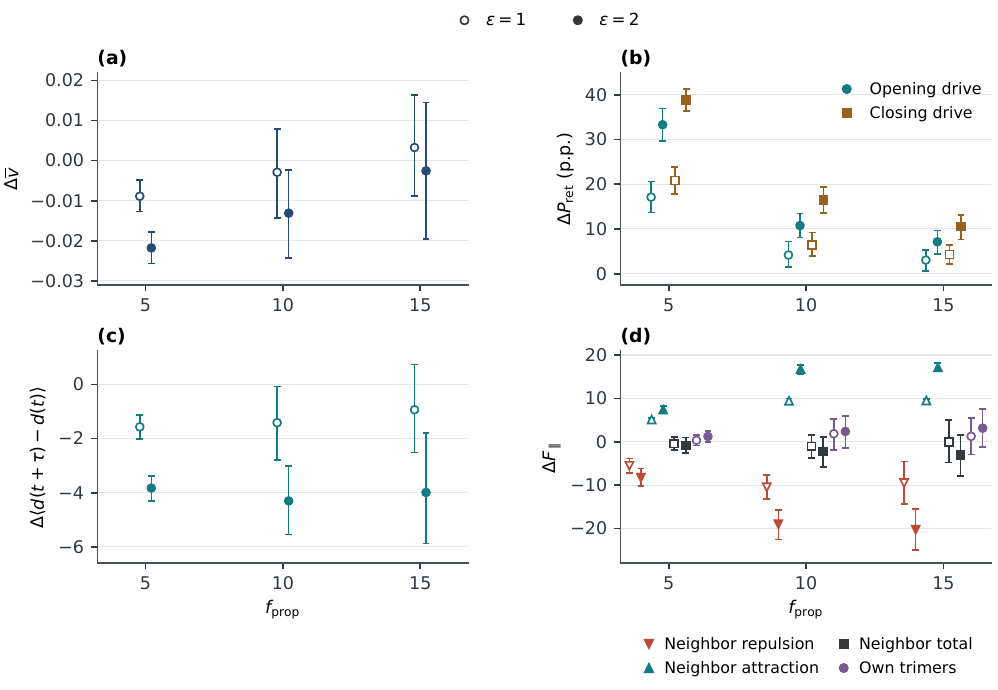}
  \caption{Differences relative to the repulsive case \(\epsilon=0\)
  at the matched contour area fraction \(\phi_A=0.55\). Open and
  filled symbols denote \(\epsilon=1\) and \(2\), respectively.
  (a) Mean interval speed. (b) Probability that an initially
  contacting pair is also in contact in the next saved frame,
  with differences in percentage points. Opening and closing
  drives correspond to positive and negative projections of the
  initial relative active force along the line of centers.
  (c) Mean change in center separation for initially contacting
  pairs. (d) Forces projected along each ring's instantaneous
  polarization. The panel shows the repulsive and attractive
  contributions from neighboring membranes, their sum, and the
  force exerted by the enclosed trimers on their own membrane.}
  \label{fig:contacts}
\end{figure}

To connect this change in transport to the motion of neighbors, we
follow pairs of rings that are in contact at the start of an interval.
A contact is defined by a minimum distance of at most \(1.25\sigma\)
between beads on the two membranes. The direction of the relative
active force along the line of centers determines whether the
initial drive tends to open or close the contact. At the same
\(\phi_A\), attraction increases the probability of finding the
same pair in contact at the next saved configuration for both
orientations of the relative drive, as shown in Fig.~\ref{fig:contacts}(b). The increase among opening pairs shows
how the attractive tail allows nearby rings to remain associated
across the sampling interval even when their initial propulsive
forces favor separation. The effect is strongest at weak propulsion
and grows further for the deeper well at \(\epsilon=2\).

The force projections in Fig.~\ref{fig:contacts}(d) show how attraction changes the loading of
these contacts. Upon adding the tail,
the repulsive contribution from neighbors becomes more opposed to
the propulsion direction. With the same repulsive force law at
\(\epsilon=0\) and \(1\), this change reflects differences in the configurations sampled by the rings and in the positions of neighboring membranes. A neighbor ahead of a ring pulls it forward
through attraction and pushes it back at a short separation.
The mean attractive projection is indeed forward and offsets much
of the additional repulsive opposition. Both contributions grow
in magnitude for \(\epsilon=2\). Their sum and the mean projected
force from the enclosed trimers change less than the individual
neighbor contributions. Attraction thus redistributes the forces
on a membrane while coupling its motion more closely to that of
its neighbors.

The increase in contact retention is accompanied by a smaller
mean increase in the separation of initially contacting pairs
[Fig.~\ref{fig:contacts}(b) and (c)]. To advance relative to its
neighbors, a ring must open contacts or slide along them. Greater
retention and smaller separation gains reflect constraints on those
rearrangements. At weak drive, these constraints accompany a lower
speed even after accounting for the active thrust. At strong propulsion,
\(\epsilon=2\) still restricts relative separation while the
interval speeds are close at the same coverage
[Fig.~\ref{fig:contacts}(a) and (c)]. Mutual membrane forces
act on the relative motion of the two rings and cancel in the
force balance for the combined center of mass of the rings and
their trimers. The sum of their active forces can carry both rings
together while attraction constrains the distance between them.
Stronger propulsion
can therefore sustain translation through the packing while adhesion
continues to couple the motion of neighboring membranes.

\section{Conclusions}

Our simulations show that membrane adhesion slows deformable rings
most strongly at weak propulsion. The slowdown persists when we add
an attractive tail at fixed short-range repulsion and compare rings at
the same contour area fraction. Matching the coverage accounts for
the changes in enclosed area associated with ring deformation.

Crowding narrows the rings and increases the polar order of the
enclosed trimers. At fixed propulsion per trimer, the resultant
active force grows while the rings advance less along their initial
polarization. The geometry of the surrounding packing therefore
helps to determine how far a ring can move under its internal drive.
Adhesion also changes how neighboring membranes load one another.
At matched coverage, the mean attractive force along the
polarization offsets much of the increase in repulsive opposition.

Attraction increases the probability of finding the same pair in
contact at the next saved frame, even when the initial relative
propulsion favors separation. At the highest propulsion and at
\(\phi_A=0.55\), the deeper Lennard--Jones potential still reduces
how far neighboring rings separate, while the mean ring speeds remain similar to those of the repulsive system. A common component of the
active forces can carry both rings together while adhesion limits
their relative motion.

The changes in contour area and trimer alignment describe how
compression feeds back on propulsion in a planar cavity. In a
tissue, the magnitude of this response will depend on how cells
redistribute deformation between their footprint and height.
The contact dynamics suggest a more general mechanical implication.
At strong propulsion, the rings can maintain similar mean speeds
while attraction increases contact retention. The forces exchanged
within a pair cancel from its total force balance, so the combined
propulsion can carry both neighbors as adhesion limits their
separation. Measuring cell displacement together with changes in
neighbor separation would test whether this mechanism contributes
to motion in a cohesive tissue.

This distinction can also be tested in assemblies of vesicles driven by
encapsulated active particles. Varying propulsion and membrane
adhesion independently, while tracking both vesicle displacements
and the separation of neighboring pairs, would show how adhesive
contacts shape local rearrangements and collective migration.

\section*{Acknowledgments}

JRB  thanks financial support from Brazilian National Council for Scientific and Technological Development (CNPq), grants n$^o$ 441728/2023-5 and n$^o$ 309600/2026-0, Fundação de Amparo à Pesquisa do Estado do Rio Grande do Sul (FAPERGS), grant n$^o$ 25/2551-0002609-1, and  Coordination for the Improvement of Higher Education Personnel (CAPES - Finance Code 001) and the Alexander von Humboldt Foundation for financial support through a research fellowship at the University of Konstanz. VC-S received support from the Junior Leader Fellowship of the "La Caixa" Foundation (LCF/BQ/PI22/11919936) and the Portuguese funding research institution (FCT) through the project 2023.12005.PEX and ERC-PTA-projects. RDMT thanks the support of FCT - Funda\c c\~ao para a Ci\^encia e Tecnologia, I.P., through projects UID/04564/2025 and 2025.15711.PTDC and also the co-funding by COMPETE 2030, Portugal 2030 and the European Union of the project with reference COMPETE2030-FEDER-00929300.

\section*{Data Availability}

The ESPResSo input to and analysis scripts
are openly available on Zenodo \cite{zenodo}.

\appendix
\section{Polarization autocorrelation at the sampling interval}
\label{app:polarization}
\begin{figure}[h!]
  \centering
  \includegraphics[width=\linewidth]{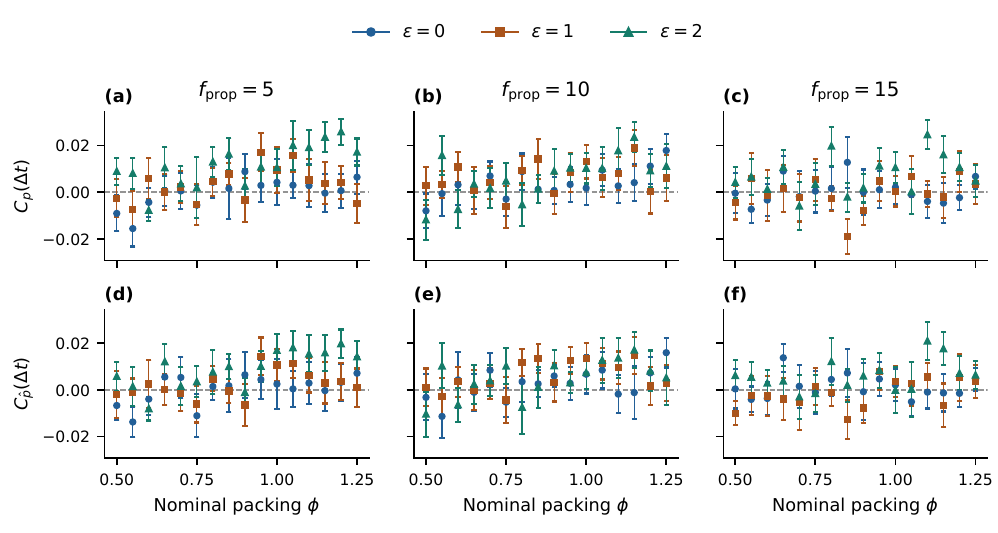}
  \caption{Polarization memory at the first sampled lag
  \(\Delta t=100\). Panels (a)--(c) show the vector autocorrelation
  and (d)--(f) show the autocorrelation of the direction alone.
  The dashed line marks zero. Error bars show \(\EP\).}
  \label{fig:polarization}
\end{figure}

We evaluate the normalized vector autocorrelation
\begin{equation}
 C_p(\tau)=
 \frac{\langle\mathbf{p}_i(t)\cdot\mathbf{p}_i(t+\tau)\rangle}
 {\sqrt{\langle|\mathbf{p}_i(t)|^2\rangle
        \langle|\mathbf{p}_i(t+\tau)|^2\rangle}}
 \label{eq:cp}
\end{equation}
and the direction autocorrelation
\(C_{\hat p}(\tau)=
\langle\widehat{\mathbf p}_i(t)\cdot\widehat{\mathbf p}_i(t+\tau)\rangle\).
The averages use the same pairs of start and end frames. Both
correlations equal unity at zero lag.

Both correlations are already small at the first saved lag and
remain close to zero at the longer sampled lags
(Fig.~\ref{fig:polarization} and the accompanying time-lag data).
Some conditions show a small residual correlation at the first lag.
Across the packing range, however, changes in the correlations are
comparable to the uncertainty of the block estimates. Both
correlations lie well below \(1/e\) at the first sampled lag,
placing the first crossing of that level within one sampling
interval. 

\bibliography{references}

@article{Garcia2015,
  author={Garcia, Simon and Hannezo, Edouard and Elgeti, Jens and Joanny, Jean-Fran{\c{c}}ois and Silberzan, Pascal and Gov, Nir S.},
  title={Physics of active jamming during collective cellular motion in a monolayer},
  journal={Proc. Natl. Acad. Sci. U.S.A.}, year={2015}, volume={112}, pages={15314--15319},
  doi={10.1073/pnas.1510973112}
}

@article{Park2015,
  author={Park, Jin-Ah and Kim, Jae Hun and Bi, Dapeng and Mitchel, Jennifer A. and Qazvini, Nader Taheri and Tantisira, Kelan and Park, Chan Young and McGill, Maureen and Kim, Sae-Hoon and Gweon, Bomi and Notbohm, Jacob and Steward, Jr., Robert and Burger, Stephanie and Randell, Scott H. and Kho, Alvin T. and Tambe, Dhananjay T. and Hardin, Corey and Shore, Stephanie A. and Israel, Elliot and Weitz, David A. and Tschumperlin, Daniel J. and Henske, Elizabeth P. and Weiss, Scott T. and Manning, M. Lisa and Butler, James P. and Drazen, Jeffrey M. and Fredberg, Jeffrey J.},
  title={Unjamming and cell shape in the asthmatic airway epithelium},
  journal={Nat. Mater.}, year={2015}, volume={14}, pages={1040--1048},
  doi={10.1038/nmat4357}
}

@article{van2014mechanical,
  title={Mechanical cell-matrix feedback explains pairwise and collective endothelial cell behavior in vitro},
  author={van Oers, Ren{\'e} FM and Rens, Elisabeth G and LaValley, Danielle J and Reinhart-King, Cynthia A and Merks, Roeland MH},
  journal={PLoS Computational Biology},
  volume={10},
  number={8},
  pages={e1003774},
  year={2014},
  publisher={Public Library of Science, San Francisco, USA}
}

@article{ramos2018capillary,
  title={Capillary network formation from dispersed endothelial cells: Influence of cell traction, cell adhesion, and extracellular matrix rigidity},
  author={Ramos, Jo{\~a}o RD and Travasso, Rui and Carvalho, Jo{\~a}o},
  journal={Physical Review E},
  volume={97},
  number={1},
  pages={012408},
  year={2018},
  publisher={APS}
}

@article{santos2015force,
  title={The force at the tip-modelling tension and proliferation in sprouting angiogenesis},
  author={Santos-Oliveira, Patr{\'\i}cia and Correia, Ant{\'o}nio and Rodrigues, Tiago and Ribeiro-Rodrigues, Teresa M and Matafome, Paulo and Rodr{\'\i}guez-Manzaneque, Juan Carlos and Sei{\c{c}}a, Raquel and Gir{\~a}o, Henrique and Travasso, Rui DM},
  journal={PLoS Computational Biology},
  volume={11},
  number={8},
  pages={e1004436},
  year={2015},
  publisher={Public Library of Science, San Francisco, CA USA}
}

@article{Wang2020,
  author={Wang, Xun and Merkel, Matthias and Sutter, Leo B. and Erdemci-Tandogan, Gonca and Manning, M. Lisa and Kasza, Karen E.},
  title={Anisotropy links cell shapes to tissue flow during convergent extension},
  journal={Proc. Natl. Acad. Sci. U.S.A.}, year={2020}, volume={117}, pages={13541--13551},
  doi={10.1073/pnas.1916418117}
}

@article{Pathak2012,
  author={Pathak, Amit and Kumar, Sanjay},
  title={Independent regulation of tumor cell migration by matrix stiffness and confinement},
  journal={Proc. Natl. Acad. Sci. U.S.A.}, year={2012}, volume={109}, pages={10334--10339},
  doi={10.1073/pnas.1118073109}
}

@article{Edgar2022,
  author  = {Edgar, L. T. and Park, H. and Crawshaw, J. R. and
             Osborne, J. M. and Eichmann, A. and Bernabeu, M. O.},
  title   = {Traffic Patterns of the Migrating Endothelium: How Force
             Transmission Regulates Vascular Malformation and
             Functional Shunting During Angiogenic Remodelling},
  journal = {Frontiers in Cell and Developmental Biology},
  year    = {2022},
  volume  = {10},
  pages   = {840066},
  doi     = {10.3389/fcell.2022.840066}
}

@article{CarmonaFontaine2008,
  author={Carmona-Fontaine, Carlos and Matthews, Helen K. and Kuriyama, Sei and Moreno, Mauricio and Dunn, Graham A. and Parsons, Maddy and Stern, Claudio D. and Mayor, Roberto},
  title={Contact inhibition of locomotion in vivo controls neural crest directional migration},
  journal={Nature}, year={2008}, volume={456}, pages={957--961},
  doi={10.1038/nature07441}
}

@article{Alert2020,
  author={Alert, Ricard and Trepat, Xavier},
  title={Physical models of collective cell migration},
  journal={Annu. Rev. Condens. Matter Phys.}, year={2020}, volume={11}, pages={77--101},
  doi={10.1146/annurev-conmatphys-031218-013516}
}

@article{Bi2016,
  author={Bi, Dapeng and Yang, Xingbo and Marchetti, M. Cristina and Manning, M. Lisa},
  title={Motility-driven glass and jamming transitions in biological tissues},
  journal={Phys. Rev. X}, year={2016}, volume={6}, pages={021011},
  doi={10.1103/PhysRevX.6.021011}
}

@article{Saito2024,
  author={Saito, Nen and Ishihara, Shuji},
  title={Cell deformability drives fluid-to-fluid phase transition in active cell monolayers},
  journal={Sci. Adv.}, year={2024}, volume={10}, pages={eadi8433},
  doi={10.1126/sciadv.adi8433}
}

@article{Hopkins2023,
  author={Hopkins, Austin and Loewe, Benjamin and Chiang, Michael and Marenduzzo, Davide and Marchetti, M. Cristina},
  title={Motility induced phase separation of deformable cells},
  journal={Soft Matter}, year={2023}, volume={19}, pages={8172--8178},
  doi={10.1039/D3SM01059G}
}

@article{Teixeira2021,
  author={Teixeira, Emanuel F. and Fernandes, Heitor C. M. and Brunnet, Leonardo G.},
  title={A single active ring model with velocity self-alignment},
  journal={Soft Matter}, year={2021}, volume={17}, pages={5991--6000},
  doi={10.1039/D1SM00080B}
}

@article{Wen2022,
  author={Wen, Haosheng and Zhu, Yu and Peng, Chenhui and Kumar, P. B. Sunil and Laradji, Mohamed},
  title={Collective motion of cells modeled as ring polymers},
  journal={Soft Matter}, year={2022}, volume={18}, pages={1228--1238},
  doi={10.1039/D1SM01640G}
}

@article{Peruani2006,
  author={Peruani, Fernando and Deutsch, Andreas and B{\"a}r, Markus},
  title={Nonequilibrium clustering of self-propelled rods},
  journal={Phys. Rev. E}, year={2006}, volume={74}, pages={030904},
  doi={10.1103/PhysRevE.74.030904}
}

@article{Bar2020,
  author={B{\"a}r, Markus and Gro{\ss}mann, Robert and Heidenreich, Sebastian and Peruani, Fernando},
  title={Self-propelled rods: Insights and perspectives for active matter},
  journal={Annu. Rev. Condens. Matter Phys.}, year={2020}, volume={11}, pages={441--466},
  doi={10.1146/annurev-conmatphys-031119-050611}
}

@article{Abaurrea2017,
  author={Abaurrea Velasco, Clara and Dehghani Ghahnaviyeh, Sepehr and Nejat Pishkenari, Hossein and Auth, Thorsten and Gompper, Gerhard},
  title={Complex self-propelled rings: a minimal model for cell motility},
  journal={Soft Matter}, year={2017}, volume={13}, pages={5865--5876},
  doi={10.1039/C7SM00439G}
}

@article{Vutukuri2020,
  author={Vutukuri, Hanumantha Rao and Hoore, Masoud and Abaurrea-Velasco, Clara and van Buren, Lennard and Dutto, Alessandro and Auth, Thorsten and Fedosov, Dmitry A. and Gompper, Gerhard and Vermant, Jan},
  title={Active particles induce large shape deformations in giant lipid vesicles},
  journal={Nature}, year={2020}, volume={586}, pages={52--56},
  doi={10.1038/s41586-020-2730-x}
}

@article{Peterson2021,
  author={Peterson, Matthew S. E. and Baskaran, Aparna and Hagan, Michael F.},
  title={Vesicle shape transformations driven by confined active filaments},
  journal={Nat. Commun.}, year={2021}, volume={12}, pages={7247},
  doi={10.1038/s41467-021-27310-8}
}

@article{VanderHam2026,
  author={van der Ham, Stijn and Matias, Andr{\'e} F. V. and Dijkstra, Marjolein and Vutukuri, Hanumantha Rao},
  title={Dynamic bidirectional coupling of membrane morphology and rod organization in flexible vesicles},
  journal={Proc. Natl. Acad. Sci. U.S.A.}, year={2026}, volume={123}, pages={e2604848123},
  doi={10.1073/pnas.2604848123}
}

@article{Schonhofer2025,
  author={Sch{\"o}nh{\"o}fer, Philipp W. A. and Glotzer, Sharon C.},
  title={Collective behavior of {flexicles}},
  journal={Proc. Natl. Acad. Sci. U.S.A.}, year={2025}, volume={122}, pages={e2426850122},
  doi={10.1073/pnas.2426850122}
}

@article{Nguyen2026,
  author={Nguyen, Anh Q. and Bera, Pradip K. and Notbohm, Jacob and Bi, Dapeng},
  title={Cell-cell adhesion as a double-edged sword in tissue fluidity},
  journal={Phys. Rev. E}, year={2026}, volume={114}, pages={034410},
  doi={10.1103/f6mt-tkgl}
}

@article{Weeks1971,
  author={Weeks, John D. and Chandler, David and Andersen, Hans C.},
  title={Role of repulsive forces in determining the equilibrium structure of simple liquids},
  journal={J. Chem. Phys.}, year={1971}, volume={54}, pages={5237--5247},
  doi={10.1063/1.1674820}
}

@article{Weik2019,
  author={Weik, Florian and Weeber, Rudolf and Szuttor, Kai and Breitsprecher, Konrad and de Graaf, Joost and Kuron, Michael and Landsgesell, Jonas and Menke, Henri and Sean, David and Holm, Christian},
  title={{ESPResSo} 4.0 -- an extensible software package for simulating soft matter systems},
  journal={Eur. Phys. J. Spec. Top.}, year={2019}, volume={227}, pages={1789--1816},
  doi={10.1140/epjst/e2019-800186-9}
}

@article{Flyvbjerg1989,
  author={Flyvbjerg, Henrik and Petersen, Henrik G.},
  title={Error estimates on averages of correlated data},
  journal={J. Chem. Phys.}, year={1989}, volume={91}, pages={461--466},
  doi={10.1063/1.457480}
}

@article{Friedl2009,
  author={Friedl, Peter and Gilmour, Darren},
  title={Collective cell migration in morphogenesis, regeneration and cancer},
  journal={Nat. Rev. Mol. Cell Biol.}, year={2009}, volume={10}, pages={445--457},
  doi={10.1038/nrm2720}
}

@article{Ladoux2017,
  author={Ladoux, Benoit and M{\`e}ge, Ren{\'e}-Marc},
  title={Mechanobiology of collective cell behaviours},
  journal={Nat. Rev. Mol. Cell Biol.}, year={2017}, volume={18}, pages={743--757},
  doi={10.1038/nrm.2017.98}
}

@article{Mertz2013,
  author={Mertz, Aaron F. and Che, Yonglu and Banerjee, Shiladitya and Goldstein, Jill M. and Rosowski, Kathryn A. and Revilla, Stephen F. and Niessen, Carien M. and Marchetti, M. Cristina and Dufresne, Eric R. and Horsley, Valerie},
  title={Cadherin-based intercellular adhesions organize epithelial cell--matrix traction forces},
  journal={Proc. Natl. Acad. Sci. U.S.A.}, year={2013}, volume={110}, pages={842--847},
  doi={10.1073/pnas.1217279110}
}

@article{Palecek1997,
  author={Palecek, S. P. and Loftus, J. C. and Ginsberg, M. H. and Lauffenburger, D. A. and Horwitz, A. F.},
  title={Integrin--ligand binding properties govern cell migration speed through cell--substratum adhesiveness},
  journal={Nature}, year={1997}, volume={385}, pages={537--540},
  doi={10.1038/385537a0}
}

@article{MoreiraSoares2020,
  author={Moreira-Soares, Maur{\'i}cio and Cunha, Susana P. and Bordin, Jos{\'e} Rafael and Travasso, Rui D. M.},
  title={Adhesion modulates cell morphology and migration within dense fibrous networks},
  journal={J. Phys.: Condens. Matter}, year={2020}, volume={32}, number={31}, pages={314001},
  doi={10.1088/1361-648X/ab7c17}
}

@article{Melo2023,
  author={Melo, Soraia and Guerrero, Pilar and Moreira Soares, Maur{\'i}cio and Bordin, Jos{\'e} Rafael and Carneiro, F{\'a}tima and Carneiro, Patr{\'i}cia and Dias, Maria Beatriz and Carvalho, Jo{\~a}o and Figueiredo, Joana and Seruca, Raquel and Travasso, Rui D. M.},
  title={The {ECM} and tissue architecture are major determinants of early invasion mediated by {E-cadherin} dysfunction},
  journal={Commun. Biol.}, year={2023}, volume={6}, pages={1132},
  doi={10.1038/s42003-023-05482-x}
}

@article{Smeets2016,
  author={Smeets, Bart and Alert, Ricard and Pe{\v{s}}ek, Ji{\v{r}}{\'i} and Pagonabarraga, Ignacio and Ramon, Herman and Vincent, Romaric},
  title={Emergent structures and dynamics of cell colonies by contact inhibition of locomotion},
  journal={Proc. Natl. Acad. Sci. U.S.A.}, year={2016}, volume={113}, pages={14621--14626},
  doi={10.1073/pnas.1521151113}
}

@article{Redner2013,
  author={Redner, Gabriel S. and Baskaran, Aparna and Hagan, Michael F.},
  title={Reentrant phase behavior in active colloids with attraction},
  journal={Phys. Rev. E}, year={2013}, volume={88}, pages={012305},
  doi={10.1103/PhysRevE.88.012305}
}

@article{Cheung2025,
  author={Cheung, Kevin J. and Horne-Badovinac, Sally},
  title={Collective migration modes in development, tissue repair and cancer},
  journal={Nat. Rev. Mol. Cell Biol.}, year={2025}, volume={26}, pages={741--758},
  doi={10.1038/s41580-025-00858-9}
}

@article{Kasuba2026,
  author={Kasuba, Krishna Chaitanya and Fl{\"a}schner, Gotthold and Jain, Akanksha and Krieg, Michael and Sharma, Upnishad and Gensbittel, Valentin and Nava, Michele M. and Camacho Rufino, Miguel and Treutlein, Barbara and Liberali, Prisca and Trepat, Xavier and J{\"u}licher, Frank and Piel, Matthieu and Iber, Dagmar and Lutolf, Matthias P. and Roska, Botond and Vassalli, Massimo and M{\"u}ller, Daniel J.},
  title={Advancing mechanobiology from single molecules to complex cellular systems},
  journal={Nat. Nanotechnol.}, year={2026}, volume={21}, pages={761--771},
  doi={10.1038/s41565-026-02179-0}
}

@article{Bijonowski2025,
  author={Bijonowski, Brent M. and Park, Jongkwon and Bergert, Martin and Teubert, Christina and Diz-Mu{\~n}oz, Alba and Galic, Milos and Wegner, Seraphine V.},
  title={Intercellular adhesion boots collective cell migration through elevated membrane tension},
  journal={Nat. Commun.}, year={2025}, volume={16}, pages={1588},
  doi={10.1038/s41467-025-56941-4}
}

@article{Fu2024,
  author={Fu, Chaoyu and Dilasser, Florian and Lin, Shao-Zhen and Karnat, Marc and Arora, Aditya and Rajendiran, Harini and Ong, Hui Ting and Nai, Mui Hoon Brenda and Phow, Sound Wai and Hirashima, Tsuyoshi and Sheetz, Michael and Rupprecht, Jean-Fran{\c{c}}ois and Tlili, Sham and Viasnoff, Virgile},
  title={Regulation of intercellular viscosity by {E-cadherin}-dependent phosphorylation of {EGFR} in collective cell migration},
  journal={Proc. Natl. Acad. Sci. U.S.A.}, year={2024}, volume={121}, pages={e2405560121},
  doi={10.1073/pnas.2405560121}
}

@article{Chastney2025,
  author={Chastney, Megan R. and Kaivola, Jasmin and Lepp{\"a}nen, Veli-Matti and Ivaska, Johanna},
  title={The role and regulation of integrins in cell migration and invasion},
  journal={Nat. Rev. Mol. Cell Biol.}, year={2025}, volume={26}, pages={147--167},
  doi={10.1038/s41580-024-00777-1}
}

@article{Montes2023,
  author={Montes, Andre R. and Gutierrez, Gabriela and Buganza Tepole, Adrian and Mofrad, Mohammad R. K.},
  title={Multiscale computational framework to investigate integrin mechanosensing and cell adhesion},
  journal={J. Appl. Phys.}, year={2023}, volume={134}, pages={114702},
  doi={10.1063/5.0164826}
}

@article{Charbonier2025,
  author={Charbonier, Frank and Zhu, Junqin and Slyman, Raleigh and Allan, Cole and Chaudhuri, Ovijit},
  title={Substrate stress relaxation regulates monolayer fluidity and leader cell formation for collectively migrating epithelia},
  journal={Proc. Natl. Acad. Sci. U.S.A.}, year={2025}, volume={122}, pages={e2417290122},
  doi={10.1073/pnas.2417290122}
}

@article{Huang2023,
  author={Huang, Junxiang and Levine, Herbert and Bi, Dapeng},
  title={Bridging the gap between collective motility and epithelial-mesenchymal transitions through the active finite {Voronoi} model},
  journal={Soft Matter}, year={2023}, volume={19}, pages={9389--9398},
  doi={10.1039/D3SM00327B}
}

@article{Graham2026,
  author={Graham, James N. and Rozman, Jan},
  title={Junctional-fluctuation-mediated fluidization of multi-phase-field epithelial monolayers},
  journal={Phys. Rev. E}, year={2026}, volume={114}, pages={024407},
  doi={10.1103/lbph-g5kd}
}

@article{Lee2023,
  author={Lee, Sophie Y. and Sch{\"o}nh{\"o}fer, Philipp W. A. and Glotzer, Sharon C.},
  title={Complex motion of steerable vesicular robots filled with active colloidal rods},
  journal={Sci. Rep.}, year={2023}, volume={13}, pages={22773},
  doi={10.1038/s41598-023-49314-8}
}

@article{Vercruysse2024,
  author={Vercruysse, El{\'e}onore and Br{\"u}ckner, David B. and G{\'o}mez-Gonz{\'a}lez, Manuel and Remson, Alexandre and Luciano, Marine and Kalukula, Yohalie and Rossetti, Leone and Trepat, Xavier and Hannezo, Edouard and Gabriele, Sylvain},
  title={Geometry-driven migration efficiency of autonomous epithelial cell clusters},
  journal={Nat. Phys.}, year={2024}, volume={20}, pages={1492--1500},
  doi={10.1038/s41567-024-02532-x}
}

@article{Barzaghi2026,
  author  = {Barzaghi, Leonardo and Mazzella, Camillo and Guidolin, Chiara
             and Ackermann, Joseph and Bellini, Edoardo and Massey, Andrew E.
             and Villa, Stefano and Frittoli, Emanuela and Green, Brenda J.
             and Palamidessi, Andrea and Cattaneo, Angela and Bachi, Angela
             and Cancila, Valeria and Tripodo, Claudio and Polo, Simona
             and Cerbino, Roberto and Cartagena-Rivera, Alexander X.
             and Voituriez, Rapha{\"e}l and Giavazzi, Fabio and Scita, Giorgio},
  title   = {Contact percolation governs collective motility via
             mechano-chemical feedback in heterogeneous breast cancer},
  journal = {Nature Communications},
  volume  = {17},
  pages   = {10622},
  year    = {2026},
  doi     = {10.1038/s41467-026-77357-8}
}

@article{AbaurreaVelasco2019,
  author  = {Abaurrea-Velasco, Clara and Auth, Thorsten and Gompper, Gerhard},
  title   = {Vesicles with internal active filaments: self-organized
             propulsion controls shape, motility, and dynamical response},
  journal = {New Journal of Physics},
  year    = {2019},
  volume  = {21},
  pages   = {123024},
  doi     = {10.1088/1367-2630/ab5c70}
}

@misc{zenodo,
  doi = {10.5281/ZENODO.24191803},
  url = {https://zenodo.org/doi/10.5281/zenodo.24191803},
  author = {José Rafael Bordin},
  title = {Bordin-Lab/active\_crowded\_cell: Release 01},
  publisher = {Zenodo},
  year = {2026},
  copyright = {Creative Commons Attribution 4.0 International}
}

\end{document}